# An Observation-Constrained Flow-Matching Solver for 3D Seismic Data Reconstruction

Xinyang Wang[1]  Hongbo Bing[1]  Xintong Dong[2,*]

[1] Key Laboratory of Modern Power System Simulation and Control & Renewable Energy Technology, Ministry of Education (Northeast Electric Power University), Jilin 132012, China
Xinyang Wang: xywang18@126.com; Hongbo Bing: bhb0913@163.com

[2] State Key Laboratory of Deep Earth Exploration and Imaging and College of Instrumentation and Electrical Engineering, Jilin University, Changchun, Jilin 130026, China
Xintong Dong: 18186829038@163.com

[*] Corresponding author: Xintong Dong (18186829038@163.com).

**Funding:** This work was supported in part by the National Natural Science Foundation of China under Grant 42574169 and in part by the Natural Science Foundation of Jilin Province under Grant 20260101031JJ.

## Abstract

Due to environmental constraints and acquisition costs, seismic data are often sparsely or irregularly sampled. Seismic data reconstruction aims to recover missing traces and restore complete seismic wavefields on a dense and regular grid, improving inversion resolution. However, reconstruction is inherently an underdetermined inverse problem, and complex missing patterns, such as large continuous gaps, further increase reconstruction uncertainty. Generative modeling (GM) has emerged as a promising paradigm for seismic data reconstruction, offering a means of characterizing reconstruction uncertainty. However, the mainstream GM approaches, particularly diffusion-based methods, typically rely on numerous reverse steps, incurring substantial inference costs that limit their scalability to large higher-dimensional data. To achieve efficient GM for three-dimensional (3D) seismic data reconstruction, we propose an observation-constrained conditional flow-matching method. The proposed method learns a conditional velocity field from paired complete and incomplete seismic records, encoding implicit priors on seismic waveform structures and spatial correlations. At inference, the learned velocity field transports a random initial state toward reconstructed seismic data through a small number of ordinary differential equation (ODE) integration steps, reducing inference time relative to the diffusion-based baseline. To represent seismic structures under continuous missing-trace conditions, a CNN–Transformer hybrid is used to parameterize the conditional velocity field, capturing both local waveform features and long-range spatial correlations. A missing-rate curriculum training strategy based on cosine annealing is introduced, enabling the model to gradually adapt from scenarios with relatively sufficient observations to high-missing conditions. Experiments on seismic data show that the proposed method improves reconstruction performance over GAN-based and diffusion-based methods, quantifies uncertainty in the reconstructed missing traces, and substantially reduces inference time relative to diffusion-based methods.

## 1 Introduction

Seismic data provide essential information for subsurface imaging, inversion, and geological interpretation (Yilmaz, 2001; Fomel, 2002; Zheng et al., 2022). However, seismic data acquisition is often constrained by complex surface conditions and economic costs (Dong et al., 2024a), resulting in sparse or irregular spatial sampling and missing traces (Yu and Wu, 2022).

Seismic data reconstruction aims to recover missing traces and restore densely and regularly sampled seismic wavefields, providing a basis for subsequent seismic processing, imaging, and inversion (Li et al., 2025a). However, reconstructing the missing seismic information from limited observations is inherently an underdetermined inverse problem, as multiple complete seismic volumes may be consistent with the same observed data (Meng et al., 2024). This challenge becomes particularly pronounced for large continuous gaps, where the lack of nearby observations makes it difficult to reliably recover the spatial continuity of seismic reflection events (Huang et al., 2022; Wang et al., 2026), increasing reconstruction uncertainty.

Existing seismic data reconstruction methods can be broadly categorized into theory-driven and data-driven approaches. Theory-driven methods mainly include prediction filtering, wave-equation-based methods, sparse representation, and low-rank constraints (Li et al., 2025b). Prediction-filtering methods recover missing traces by exploiting the predictability of seismic data in the time or frequency domain, but their performance depends on the accuracy of filter estimation and the choice of prediction parameters, and may degrade under high missing ratios and complex geological structures (Li et al., 2018; Liu and Fomel, 2011). Wave-equation-based methods extrapolate missing data according to wave-propagation physics and therefore have a clear geophysical basis; however, they generally rely on sufficiently accurate subsurface velocity models (Ronen, 1987). Sparse-representation methods formulate reconstruction as a sparsity-constrained optimization problem by exploiting the sparse characteristics of seismic data in a suitable transform domain, but their performance depends strongly on how well the selected transform basis represents complex seismic structures (Herrmann and Hennenfent, 2008; Wu et al., 2021). Low-rank methods recover missing data by exploiting the low-rank properties of seismic data in appropriate matrix or tensor representations. However, the low-rank assumption may become less valid in the presence of complex structures, strong nonstationarity, or severely limited observations (Oropeza and Sacchi, 2011; Huang et al., 2025). Overall, these approaches rely heavily on predefined mathematical or physical priors, and their performances can be limited in complex missing cases.

With the rapid development of deep learning, data-driven methods have provided great potential for seismic data reconstruction by learning seismic waveform and structural features directly from training data (Chai et al., 2021; Dong et al., 2024b; Dong et al., 2026). Compared with 2D seismic data, 3D seismic volumes contain information along the time, inline, and crossline directions, providing richer spatial correlations for reconstruction. 3D convolutional architectures, including Convolutional Neural Networks (CNNs) and U-Nets, have achieved promising results in scenarios such as random missing traces by exploiting local receptive fields and multiscale feature representations (Mukherjee et al., 2026). However, their ability to capture long-range spatial dependencies is limited (Wang et al., 2024a), which may lead to insufficient structural recovery under large-scale or continuous missing conditions. Transformer-based methods introduce self-attention to enhance long-range feature interactions and therefore provide an effective means of modeling complex spatial structures (Peng et al., 2023; Dong et al., 2025), but their computational and memory costs increase rapidly with data size, resulting in substantial computational burden for high-dimensional seismic applications(Guo et al., 2023). Moreover, these methods learn a deterministic mapping from incomplete observations to a single reconstruction, limiting their ability to represent multiple plausible solutions to the underdetermined inverse problem. Generative adversarial networks (GANs) have also been investigated for seismic data reconstruction (Dou et al., 2023; Yao et al., 2024), where adversarial learning helps improve the realism and structural continuity of reconstructed data (Wang et al., 2021; Yu et al., 2025). However, adversarial training can be unstable (Dong and Li, 2021) and susceptible to mode collapse. Moreover, GAN-based reconstruction methods that use deterministic generators generally produce a single reconstruction for each observation, limiting their ability to characterize the uncertainty associated with missing data.

More recently, diffusion models have attracted increasing attention in seismic reconstruction owing to their ability to model complex data distributions through a progressive denoising process (Wang et al., 2024b; Wang et al., 2025b; Gong et al., 2025). By sampling from the learned conditional distribution, diffusion models can generate multiple plausible reconstructions, providing a means to characterize the uncertainty associated with missing seismic data. Nevertheless, conventional diffusion models typically require numerous iterative sampling steps (Wang et al., 2025a). Although accelerated sampling methods have been developed (Song et al., 2021; Lu et al., 2022; Wei et al., 2024), repeated neural network evaluations can still incur substantial computational costs for high-dimensional seismic data (Liu and Ma, 2024).

Flow matching (FM) has recently emerged as an alternative generative modeling framework that learns a continuous velocity field to transport samples between a simple prior distribution and the data distribution (Lipman et al., 2023). Unlike conventional diffusion models that rely on iterative denoising, FM directly learns the velocity field along a prescribed probability path and generates samples by solving an ordinary differential equation (ODE). Previous studies have shown that appropriately designed probability paths can yield simpler transport dynamics and enable accurate generation with fewer numerical integration steps (Liu et al., 2023; Tong et al., 2024). This provides a promising approach to reducing the sampling cost of generative models, particularly for high-dimensional seismic data. Furthermore, the probabilistic nature of FM makes it well suited to underdetermined seismic reconstruction, where multiple plausible solutions may be consistent with the available observations.

To address the uncertainty associated with underdetermined seismic reconstruction and the high inference cost of diffusion-based generative methods, we propose an observation-conditioned flow-matching (OCFM) method for 3D seismic data reconstruction. The proposed method learns a conditional velocity field from paired complete and incomplete seismic data, capturing implicit priors on seismic waveform structures and spatial correlations. During inference, the learned velocity field guides the continuous evolution from Gaussian noise to reconstructed seismic data through ordinary differential equation integration, while preserving the observed traces. This formulation enables probabilistic reconstruction with relatively few integration steps. To effectively recover seismic structures under continuous missing conditions, a hybrid CNN–Transformer network is developed to capture both local waveform features and long-range spatial dependencies. Furthermore, a cosine-annealed missing-ratio curriculum is introduced to progressively increase reconstruction difficulty, allowing the network to adapt from relatively well-observed conditions to large continuous gaps. The proposed method provides a framework for uncertainty-aware seismic reconstruction while reducing inference costs compared with conventional diffusion-based approaches.

The remainder of this paper is organized as follows. Section 2 presents the proposed OCFM method for 3D seismic data reconstruction. Section 3 presents the experimental results and discusses the reconstruction performance of the proposed method under different missing-data scenarios. Section 4 discusses missing patterns, uncertainty, and computational cost. Finally, Section 5 summarizes the main conclusions of the paper.

# 2 Methodology

## 2.1 Problem Formulation

3D seismic data record the spatio-temporal response of seismic wave propagation in the subsurface and exhibit characteristic waveform continuity and spatial coherence. Let the complete 3D seismic data be denoted by $\mathbf{X} \in \mathbb{R}^{N_t \times N_x \times N_y}$, where $N_t$, $N_x$, and $N_y$ denote the numbers of samples along the time, inline, and crossline directions, respectively. In practical acquisition, seismic observations might be incomplete due to acquisition and observational limitations. Thus, the observed data can be expressed as

$$\mathbf{Y} = \mathbf{M} \odot \mathbf{X}, \tag{1}$$

where $\mathbf{Y}$ denotes the incomplete seismic data, $\mathbf{M}$ is a binary sampling mask, and $\odot$ denotes element-wise multiplication. Specifically, $M_{i,j,k} = 1$ indicates the observed sample, whereas $M_{i,j,k} = 0$ indicates a missing sample. Different spatial configurations and sampling ratios of $\mathbf{M}$ can therefore represent various observation conditions.

The objective of 3D seismic reconstruction is to recover the missing traces from the available observations. However, the available observations cannot uniquely determine the missing seismic traces, as multiple complete seismic volumes may be consistent with the same observed data. The set of admissible solutions can be expressed as

$$\mathcal{S}(\mathbf{Y}, \mathbf{M}) = \{\mathbf{Z} \in \mathbb{R}^{N_t \times N_x \times N_y} \mid \mathbf{M} \odot \mathbf{Z} = \mathbf{Y}\}, \tag{2}$$

where $\mathbf{Z}$ denotes a candidate result. Consequently, seismic reconstruction is inherently an underdetermined inverse problem, as the missing data cannot be uniquely determined from the observations alone. This challenge becomes particularly pronounced in the presence of large continuous gaps, where the lack of nearby observations makes it difficult to infer the missing seismic structures from spatial correlations, leading to increased reconstruction uncertainty.

In a Bayesian framework, reconstruction ambiguity is characterized by the posterior distribution of complete seismic data conditioned on the observed seismic data and the corresponding sampling mask:

$$p(\mathbf{X} \mid \mathbf{Y}, \mathbf{M}) \propto p(\mathbf{Y} \mid \mathbf{X}, \mathbf{M}) p_{\text{data}}(\mathbf{X}), \tag{3}$$

where $p_{\text{data}}(\mathbf{X})$ represents the prior distribution of complete seismic data, and $p(\mathbf{Y} \mid \mathbf{X}, \mathbf{M})$ denotes the observation likelihood. Here, the sampling mask is assumed to be independent of the complete seismic data. In equation (3), the likelihood imposes consistency with the observed samples, while the prior provides statistical constraints on plausible seismic events and spatial structures. The posterior distribution therefore describes the possible complete seismic data consistent with the observations and the seismic data prior.

The effect of incomplete observations on reconstruction uncertainty can be further interpreted from an information-theoretic perspective. For finite-precision representations of seismic data, the conditional mutual information is defined as

$$I(\mathbf{X}; \mathbf{Y} \mid \mathbf{M}) = H(\mathbf{X} \mid \mathbf{M}) - H(\mathbf{X} \mid \mathbf{Y}, \mathbf{M}), \tag{4}$$

where $I(\cdot;\cdot|\cdot)$ denotes conditional mutual information, $H(\cdot|\cdot)$ denotes conditional Shannon entropy. The conditional entropy quantifies the uncertainty remaining after the observed data and their locations are specified. Reducing the number of observations generally weakens the constraints on the missing data, whereas different missing patterns may provide different amounts of information even at the same missing ratio.

Accordingly, 3D seismic reconstruction is formulated as the estimation of the conditional distribution $p(\mathbf{X} \mid \mathbf{Y}, \mathbf{M})$, rather than a deterministic estimate of the missing data. By learning this distribution, multiple plausible reconstructions can be generated under the same observational constraints, providing a basis for characterizing reconstruction uncertainty.

## 2.2 Observation-Conditioned Flow Matching

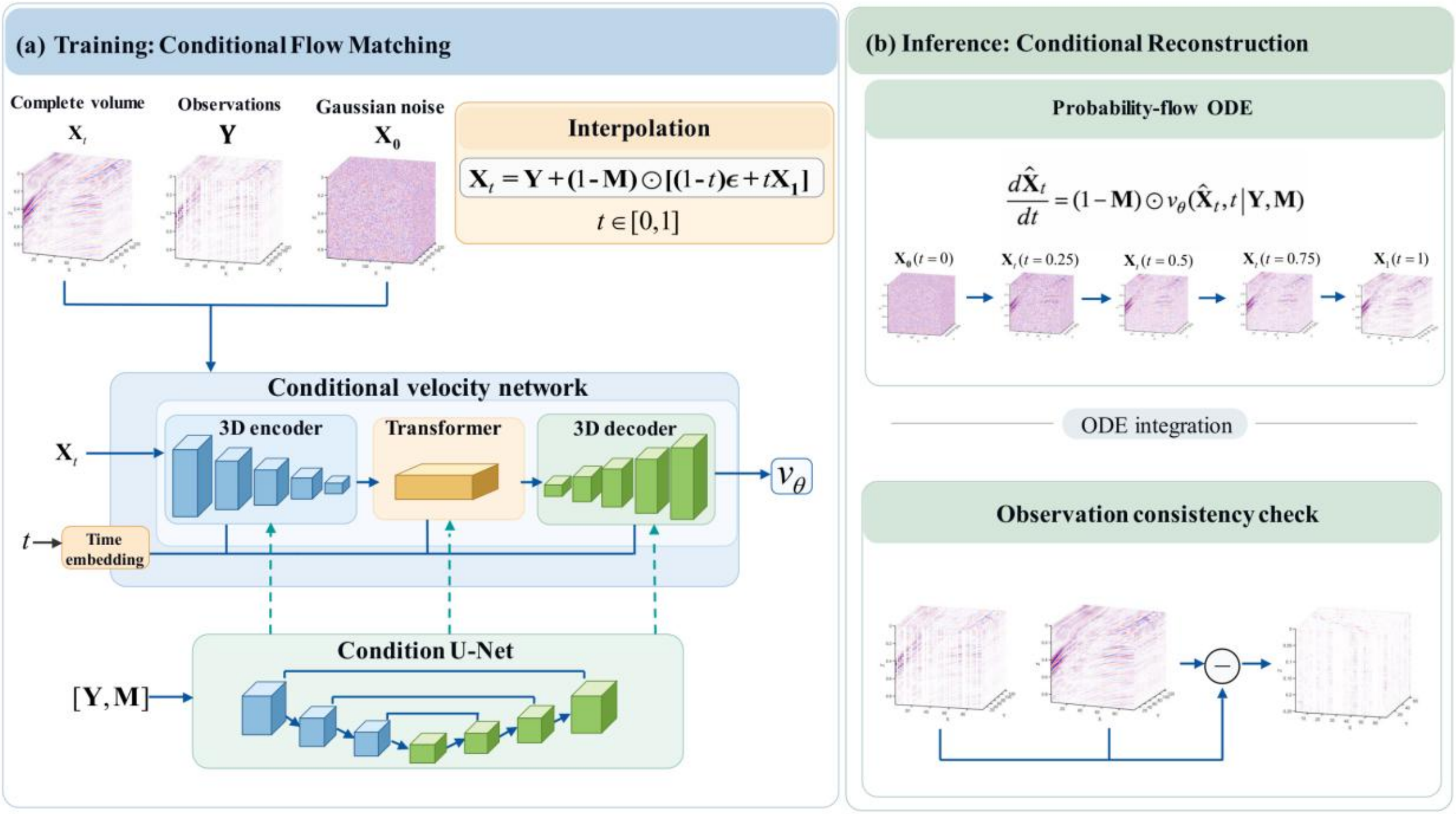

Fig. 1. Framework of the proposed observation-conditioned flow-matching method for 3D seismic data reconstruction.

As described in Section 2.1, seismic data reconstruction is inherently underdetermined because the available observations cannot uniquely determine the missing traces, allowing multiple complete seismic volumes to satisfy the same observational constraints. To account for this nonuniqueness, we formulate reconstruction as learning the conditional distribution $p(\mathbf{X} \mid \mathbf{Y}, \mathbf{M})$. We adopt conditional flow matching (CFM) to model this distribution through a continuous probability flow, allowing complete seismic data to be generated under the available observational constraints.

Let $\mathbf{X}_1 \sim p_{\text{data}}(\mathbf{X})$ denote a complete seismic volume, and let $\mathbf{M}$ be its corresponding observation mask. The observed data are given by $\mathbf{Y} = \mathbf{M} \odot \mathbf{X}_1$. We further define the missing-region mask as $\mathbf{G} = \mathbf{1} - \mathbf{M}$. To preserve the observed traces during generation, the initial state is constructed by introducing Gaussian noise only at the missing locations:

$$\mathbf{X}_0 = \mathbf{Y} + \mathbf{G} \odot \boldsymbol{\epsilon}, \qquad \boldsymbol{\epsilon} \sim \mathcal{N}(\mathbf{0}, \mathbf{I}). \tag{5}$$

Thus, the initial state retains the observed seismic traces while the missing region follows a Gaussian reference distribution.

Following the linear interpolation formulation of flow matching, a continuous probability path between $\mathbf{X}_0$ and $\mathbf{X}_1$ is defined as

$$\mathbf{X}_t = (1 - t)\mathbf{X}_0 + t\mathbf{X}_1, \qquad t \in [0,1]. \tag{6}$$

Substituting equation (5) into equation (6) gives

$$\mathbf{X}_t = \mathbf{Y} + \mathbf{G} \odot \left[(1 - t)\boldsymbol{\epsilon} + t\mathbf{X}_1\right]. \tag{7}$$

This construction ensures that $\mathbf{M} \odot \mathbf{X}_t = \mathbf{Y}$ for all $t \in [0,1]$. Consequently, the observed traces remain unchanged throughout the probability path, and the transport process is restricted to the missing region.

The target velocity associated with this path is obtained by differentiating $\mathbf{X}_t$ with respect to flow time:

$$\mathbf{U}_t = \frac{d\mathbf{X}_t}{dt} = \mathbf{X}_1 - \mathbf{X}_0 = \mathbf{G} \odot (\mathbf{X}_1 - \boldsymbol{\epsilon}). \tag{8}$$

The target velocity is therefore zero at observed locations and describes the transport from Gaussian noise toward the corresponding seismic data in the missing region.

To incorporate the available seismic information, we parameterize the velocity field using a neural network conditioned on the observed data and sampling mask:

$$\mathbf{V}_\theta = v_\theta(\mathbf{X}_t, t \mid \mathbf{Y}, \mathbf{M}), \tag{9}$$

where $\theta$ denotes the network parameters. The intermediate state $\mathbf{X}_t$ provides the evolving seismic data, whereas $\mathbf{Y}$ and $\mathbf{M}$ specify the available observations and their spatial distribution. The conditional velocity field is learned to approximate the target velocity along the prescribed probability path, thereby guiding the reconstruction of missing seismic information under different observation conditions.

Once the conditional velocity field has been learned, reconstruction is performed by integrating the learned velocity field from $t = 0$ to $t = 1$:

$$\begin{aligned} \frac{d\widehat{\mathbf{X}}_t}{dt} &= \mathbf{G} \odot v_\theta\left(\widehat{\mathbf{X}}_t, t \mid \mathbf{Y}, \mathbf{M}\right), \\ \widehat{\mathbf{X}}_0 &= \mathbf{Y} + \mathbf{G} \odot \boldsymbol{\epsilon}. \end{aligned} \tag{10}$$

The observation pair $(\mathbf{Y}, \mathbf{M})$ remains fixed during integration. Because the velocity field is masked by $\mathbf{G}$, only the missing samples are updated, while the observed traces remain unchanged.

During inference, the conditional velocity field advances the current state from $t_j$ to $t_{j+1}$ through numerical integration:

$$\widehat{\mathbf{X}}_{t_{j+1}} = \text{ODEStep}\left(\widehat{\mathbf{X}}_{t_j}, f_\theta, t_j, \Delta t_j\right), \tag{11}$$

where $\Delta t_j = t_{j+1} - t_j$ denotes the integration step size, and $f_\theta(\mathbf{Z}, t) = \mathbf{G} \odot v_\theta(\mathbf{Z}, t \mid \mathbf{Y}, \mathbf{M})$ is the masked velocity function. The mask is applied at each velocity evaluation during numerical integration.

Since the initial state satisfies $\mathbf{M} \odot \widehat{\mathbf{X}}_0 = \mathbf{Y}$ and the velocity is zero at observed locations, the reconstructed state satisfies

$$\mathbf{M} \odot \widehat{\mathbf{X}}_t = \mathbf{Y}, \qquad t \in [0,1]. \tag{12}$$

Thus, the probability flow evolves only within the missing region while preserving consistency with the available seismic observations.

The final reconstruction is obtained as $\widehat{\mathbf{X}} = \widehat{\mathbf{X}}_1$. For a fixed observation pair, different Gaussian initializations can produce multiple reconstructed seismic volumes. These samples provide an approximation to the learned conditional distribution and can be used to examine the uncertainty associated with missing seismic information.

## 2.3 Observation-Conditioned Velocity-Field Network

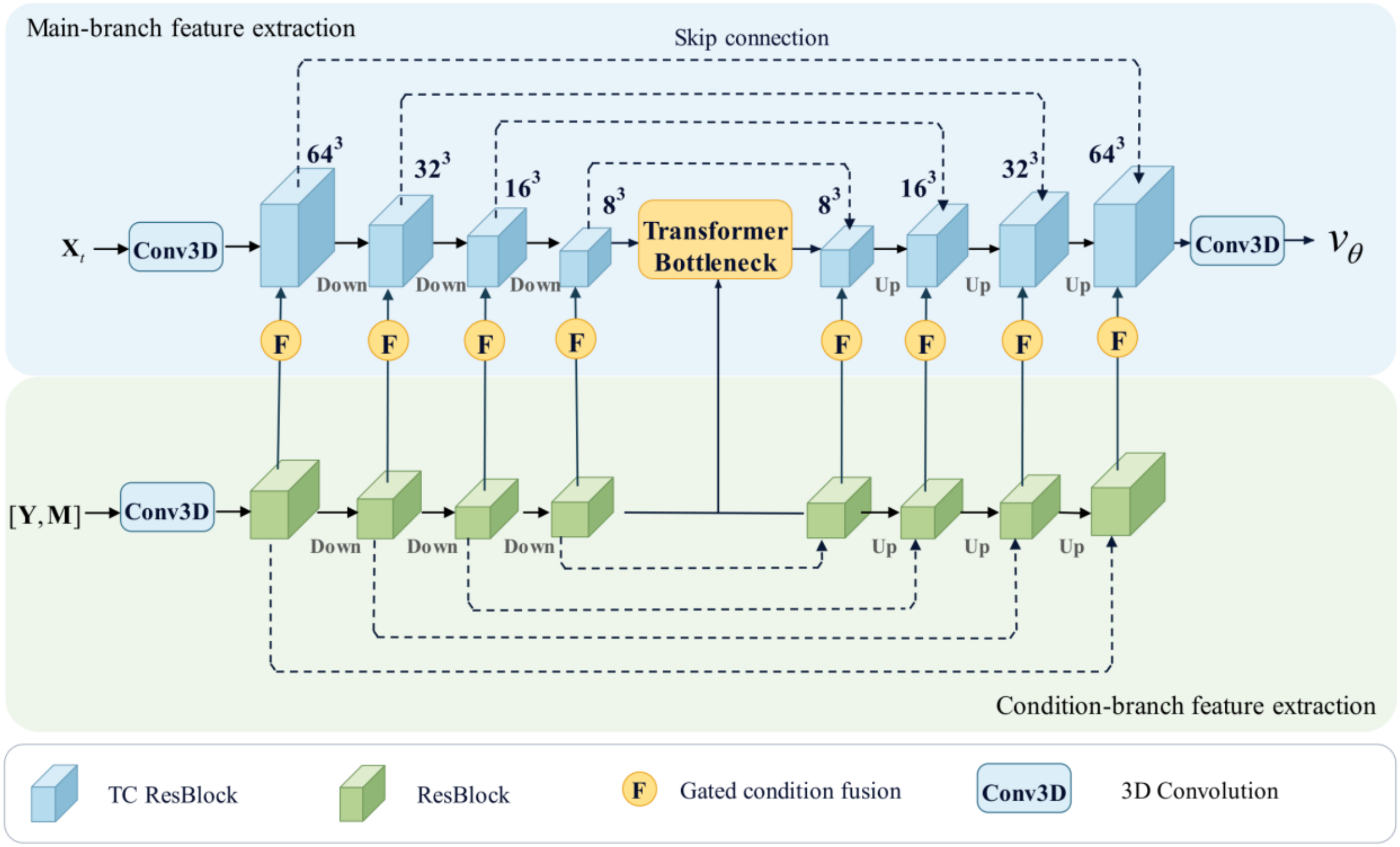

Fig. 2. Architecture of the proposed observation-conditioned velocity-field network.

The conditional velocity field $v_\theta(\mathbf{X}_t, t \mid \mathbf{Y}, \mathbf{M})$ governs the evolution of the intermediate seismic state during reconstruction. Accurate velocity estimation requires the network to characterize the evolving seismic features while incorporating the available observations and their spatial distribution. To capture 3D seismic data characteristics, we develop an observation-conditioned hybrid CNN–Transformer network for conditional velocity-field prediction, as illustrated in Figure 2.

The network consists of a main branch and a conditioning branch. The main branch takes the intermediate flow state $\mathbf{X}_t$ as input, whereas the conditioning branch independently encodes the incomplete observations $\mathbf{Y}$ and the corresponding sampling mask $\mathbf{M}$. Transformer-based attention modules are employed to model long-range spatial dependencies and incorporate observation information, while multiscale gated feature fusion integrates the conditioning features into the main branch. The network produces a 3D velocity field with the same spatial dimensions as $\mathbf{X}_t$.

### Main-branch feature extraction

The main branch is built upon a hierarchical 3D U-Net with an encoder–decoder structure. An initial 3D convolution projects the single-channel intermediate state $\mathbf{X}_t$ into a higher-dimensional feature space. The encoder extracts seismic features at multiple scales using residual convolutional blocks and downsampling. We first encode the flow time $t$ using sinusoidal positional encoding and then incorporate the encoded time representation into the main branch. The resulting time embedding is incorporated into the residual blocks at different resolution levels, allowing the network to adjust its feature representations according to the current stage of the probability flow.

The convolutional encoder captures local waveform characteristics and spatial correlations, while the hierarchical structure progressively enlarges the receptive field (Dong et al., 2022). Skip connections between the encoder and decoder preserve high-resolution information during feature reconstruction.

### Conditioning-branch feature extraction

To incorporate the observed seismic data into velocity estimation, a separate 3D U-Net encodes the incomplete observations and their sampling mask. Unlike the main branch, the conditioning branch does not receive the flow-time embedding. Its output therefore depends only on the fixed observation pair $(\mathbf{Y}, \mathbf{M})$.

The observation features extracted at different resolution levels are represented by

$$\mathbf{C}^{(l)} = E_{\mathrm{cond}}^{(l)}([\mathbf{Y}, \mathbf{M}]), \qquad l = 1, \ldots, L, \tag{13}$$

where $E_{\mathrm{cond}}^{(l)}$ denotes the conditioning network output at the $l$th resolution level and $\mathbf{C}^{(l)}$ is the corresponding observation feature. These multiscale features provide observation information for the subsequent attention and gated feature fusion modules.

### Transformer bottleneck

Although convolutional operations are effective for extracting local seismic features, their effective receptive fields may limit the representation of long-range spatial dependencies. This limitation is particularly relevant to large continuous gaps, where the missing seismic traces may be separated from the available observations by substantial spatial distances. To address this issue, Transformer blocks are introduced at the bottleneck of the main U-Net to capture long-range spatial dependencies. Mask-guided cross-attention is further employed to incorporate observation information from the conditioning branch.

Let the bottleneck feature be $\mathbf{F}_b \in \mathbb{R}^{C_b \times D_b \times H_b \times W_b}$, where $C_b$ denotes the number of feature channels and $D_b$, $H_b$, and $W_b$ are the feature dimensions along the three seismic axes.

After flattening the spatial dimensions and applying a linear projection, the feature sequence is represented as $\mathbf{Z} \in \mathbb{R}^{N_b \times d}$, where $N_b = D_b H_b W_b$ is the number of tokens and $d$ denotes the embedding dimension.

Spatial positional embeddings $\mathbf{P}$ are added to preserve the spatial arrangement of the 3D features. A projected time embedding $\mathbf{T}(t)$ is also added to each token. The resulting sequence is processed by the Transformer blocks:

$$\tilde{\mathbf{Z}} = \mathrm{Transformer}\left(\mathbf{Z} + \mathbf{P} + \mathbf{T}(t)\right). \tag{14}$$

Through self-attention, spatially separated features can interact within the bottleneck representation. This enables the network to model long-range dependencies among seismic traces and improves the representation of spatially coherent structures across poorly observed regions. Performing self-attention at reduced spatial resolution also limits its computational and memory requirements compared with applying attention to the full-resolution volume.

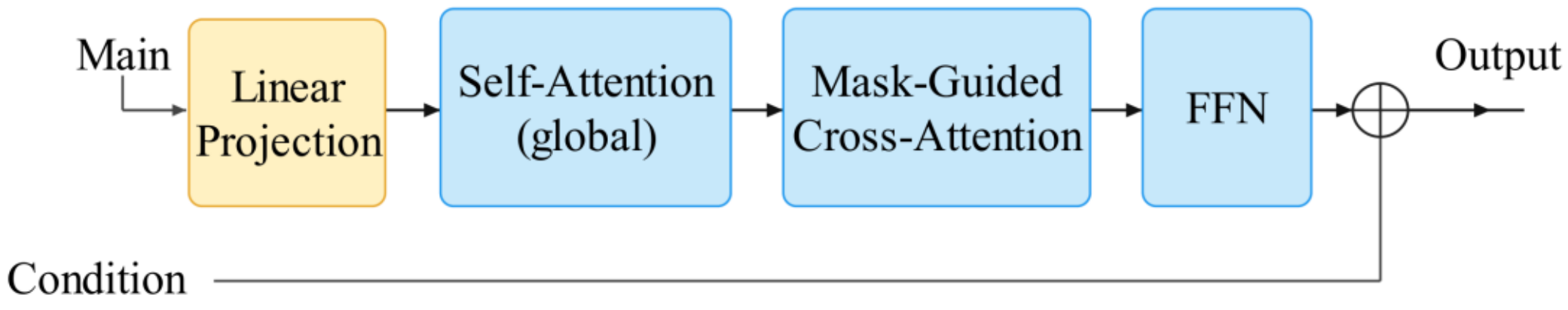

Fig. 3. Transformer bottleneck.

While self-attention models spatial dependencies within the main branch, mask-guided cross-attention incorporates observation information from the conditioning branch. We introduce mask-guided cross-attention at the bottleneck and at an intermediate decoder resolution.

At each attention resolution, the binary sampling mask $\mathbf{M}$ is average-pooled to the corresponding token grid. Let $r_j \in [0,1]$ denote the fraction of observed voxels represented by token $j$. A token is selected as a query when its corresponding block contains missing voxels ($r_i < 1$). Tokens whose blocks contain observed voxels ($r_j > 0$) provide keys and values through the conditioning features. Partially observed blocks may therefore contribute to both sets.

For the selected query and key tokens, the attention weights are calculated as

$$a_{ij} = \frac{\exp\left(\frac{\mathbf{q}_i^{\top}\mathbf{k}_j}{\sqrt{d_k}} + \beta \log(\max(r_j, \varepsilon_r))\right)}{\sum_{m \in \mathcal{O}} \exp\left(\frac{\mathbf{q}_i^{\top}\mathbf{k}_m}{\sqrt{d_k}} + \beta \log(\max(r_m, \varepsilon_r))\right)}, \quad j \in \mathcal{O}, \tag{15}$$

where $\mathcal{O} = \{j : r_j > 0\}$ denotes the set of tokens containing observed samples, $\mathbf{q}_i$ is the main-branch query vector, and $\mathbf{k}_j$ is the key vector derived from the conditioning features. The parameter $d_k$ denotes the key dimension. The logarithmic bias accounts for the proportion of observed samples within each key block. In the implementation, $\beta = 1$ and $\varepsilon_r = 10^{-6}$.

The cross-attention output is obtained by aggregating the corresponding condition value vectors:

$$\mathbf{o}_i = \sum_{j \in \mathcal{O}} a_{ij}\, \mathbf{v}_j, \qquad i \in \mathcal{Q}, \tag{16}$$

where $\mathcal{Q} = \{i : r_i < 1\}$ denotes the query token set and $\mathbf{v}_j$ is the condition value vector. The attention output, after projection, is added to the main-branch features only at the selected query positions. Tokens outside $\mathcal{Q}$ are not updated by this cross-attention operation.

In addition to the observation fraction, the query representation incorporates the spatial distance to the available seismic traces. For each missing trace, we measure two inline distances to the closest observed traces on either side. We normalize the smaller and larger valid distances by a reference length of 64 traces, and normalize the number of available sides by two. These three values form the descriptor.

When an observed trace is available on only one side, the corresponding distance is used for both distance components. When no observed trace is available on either side, the descriptor is set to zero. For each attention token, these descriptors are averaged over the missing voxels within its spatial block and projected through a linear layer. The resulting embedding is added to the query representation before cross-attention. This provides additional information about the relative spatial positions of the missing and observed traces.

At the bottleneck, mask-guided cross-attention is applied after the Transformer self-attention blocks. The resulting features are normalized, projected, and reshaped into a 3D feature map before being passed to the decoder.

A second mask-guided cross-attention module is introduced at an intermediate decoder resolution, following the first upsampling operation and gated observation-feature fusion. The two cross-attention modules use separate parameters and positional embeddings. This design allows observation information to be incorporated at both coarse and intermediate spatial scales.

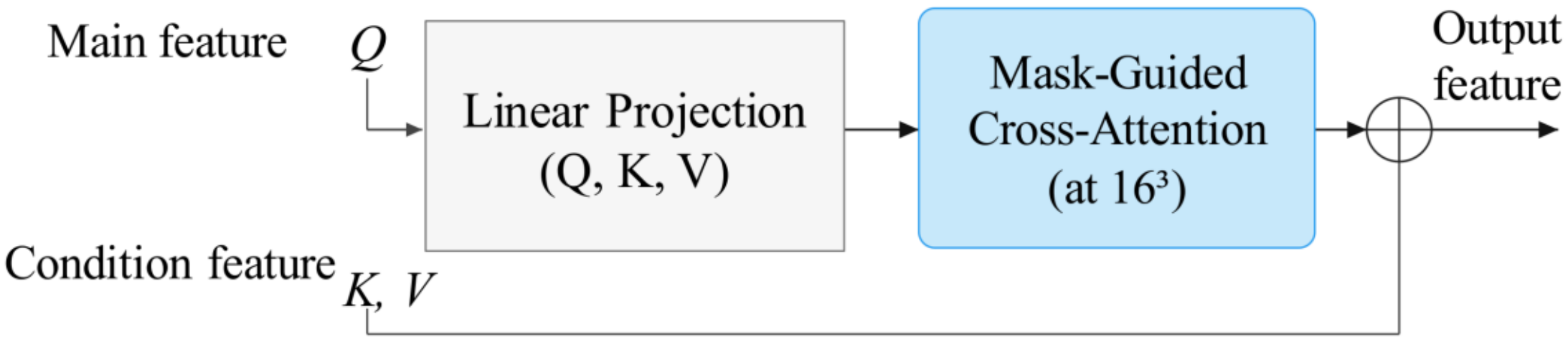

Fig. 4. Mask-guided cross-attention.

## Gated feature fusion

To integrate the observation features extracted by the conditioning branch, gated residual fusion is applied at multiple resolution levels. At all resolution levels, the conditioning features are integrated into the corresponding main-branch encoder and decoder features through gated residual fusion:

$$\tilde{\mathbf{F}}^{(l)} = \mathbf{F}^{(l)} + \mathbf{A}^{(l)} \odot P^{(l)}\left(\mathbf{C}^{(l)}\right), \tag{17}$$

where $\mathbf{F}^{(l)}$ denotes the main-branch feature, $P^{(l)}$ is a $1 \times 1 \times 1$ convolution used for channel alignment, and $\mathbf{A}^{(l)}$ is a learnable gating map defined as

$$\mathbf{A}^{(l)} = \mathrm{Sigmoid}(\mathrm{Conv}_{3\times3\times3}([\mathrm{GN}(\mathbf{F}^{(l)}), P^{(l)}(\mathbf{C}^{(l)})])), \tag{18}$$

where $\mathrm{GN}$ denotes group normalization. The gate adaptively controls the contribution of the observation features at different spatial locations and channels. This allows the main branch to incorporate the observed seismic amplitudes and sampling information throughout the multiscale feature hierarchy.

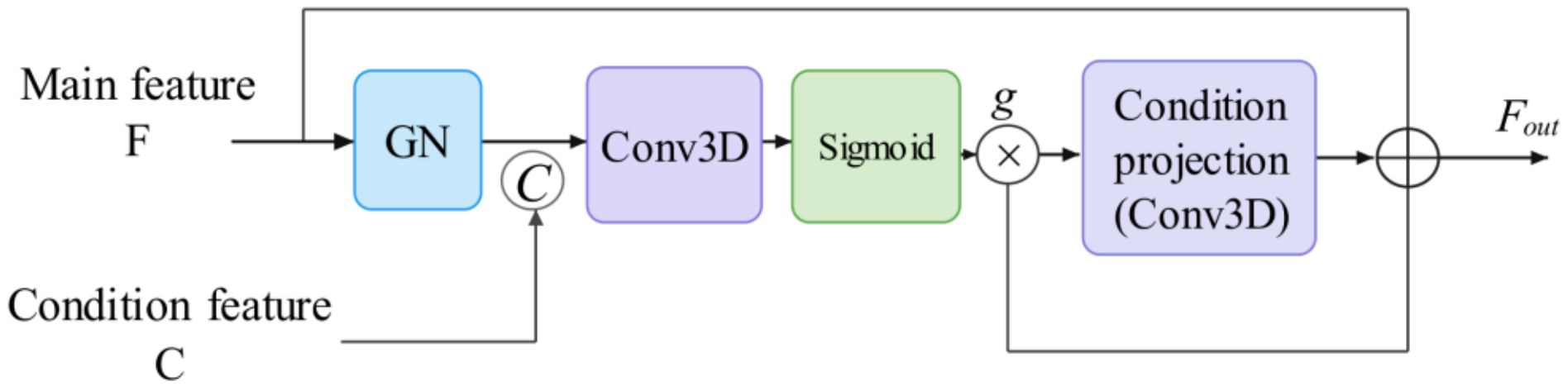

Fig. 5. Gated feature fusion.

## 2.4 Training Strategy

The network is trained by minimizing the difference between the predicted velocity and the target velocity defined in Section 2.2. Since the observed traces remain fixed during the probability flow, the loss is evaluated only at missing locations:

$$\mathcal{L}_{\mathrm{OCFM}}(\theta) = \mathbb{E}_{\mathbf{X}_1,\mathbf{M},\boldsymbol{\epsilon},t}\left[\frac{\left\|\mathbf{G}\odot\left(v_\theta(\mathbf{X}_t, t \mid \mathbf{Y},\mathbf{M}) - \mathbf{U}_t\right)\right\|_2^2}{\|\mathbf{G}\|_1}\right], \tag{19}$$

where $t \sim \mathcal{U}(0,1)$ and $\|\mathbf{G}\|_1$ denotes the number of missing samples. The expectation is taken over complete seismic volumes, sampling masks, Gaussian noise, and flow time, with the loss evaluated for nonempty missing regions. By minimizing this objective, the network learns an observation-conditioned velocity field under different missing configurations.

We construct training observations by applying masks with different gap widths and spatial locations to complete seismic volumes. However, training the network directly on large continuous gaps is challenging because the lack of nearby observed traces provides insufficient information for recovering the missing seismic structures. To alleviate this difficulty, we introduce a cosine-annealed missing-ratio curriculum that progressively increases the reconstruction difficulty during training.

The missing ratio at training iteration $k$ is defined as

$$r_k = \begin{cases} \dfrac{r_{\max}}{2}\left[1 - \cos\left(\dfrac{\pi k}{K_c}\right)\right], & 0 \le k \le K_c, \\ u_k, \quad u_k \sim \mathcal{U}(0.30, 0.50), & K_c < k \le K_{\mathrm{train}}. \end{cases} \tag{20}$$

where $r_{\max} = 0.50$ is the maximum missing ratio during the curriculum stage, $K_c$ denotes the number of curriculum iterations, and $K_{\mathrm{train}}$ is the total number of training iterations. During the curriculum stage, the missing ratio gradually increases from zero to 50% following a cosine schedule. After this stage, training continues with missing ratios uniformly sampled from $[0.30, 0.50]$ and randomly sampled spatial configurations.

The curriculum raises the missing ratio from zero to $r_{\max}$, so the network sees increasingly incomplete observations. Early in training, the available traces still provide enough spatial information to learn the conditional velocity field. As the missing ratio increases, the network is gradually exposed to more challenging reconstruction tasks involving larger continuous gaps and fewer neighboring observations. Training samples containing no missing traces do not contribute to the OCFM loss, as the loss function is defined only for the missing seismic samples. Such training samples are therefore omitted from the loss calculation.

# 3 Experiment

## 3.1 Experimental Setup

To evaluate the reconstruction performance, we compare OCFM with three baseline algorithms: POCS (Abma and Kabir, 2006), MDA-GAN (Dou et al., 2023), and SeisFusion (Wang et al., 2024b). POCS is a traditional reconstruction algorithm, whereas MDA-GAN and SeisFusion are deep learning methods based on generative adversarial networks and diffusion models, respectively. The parameters of these methods are configured according to their original papers.

Two datasets are used to evaluate the reconstruction performance. The first dataset is the field Kerry dataset, which has a sampling interval of 4 ms. The second dataset is the Mobil AVO Viking Graben Line 12 dataset, which is a field prestack seismic dataset with a sampling interval of 4 ms. For the Kerry dataset, a continuous 3-D subvolume with a size of $512 \times 192 \times 512$ is first cropped from the original data. The cropped volume is then divided along the third dimension into a training candidate region of size $512 \times 192 \times 448$ and a testing region of size $512 \times 192 \times 64$. Since the original Mobil AVO Viking Graben Line 12 dataset has a relatively shorter third dimension, a continuous subvolume with a size of $832 \times 512 \times 120$ is extracted. The extracted volume is divided along the second dimension into a training region of size $832 \times 448 \times 120$ and a testing region of size $832 \times 64 \times 120$. For all datasets, the spatial regions are divided before applying the sliding-window sampling strategy. All comparison methods are trained and evaluated using exactly the same training and testing sets. Figure 6 illustrates the dataset partitioning scheme.

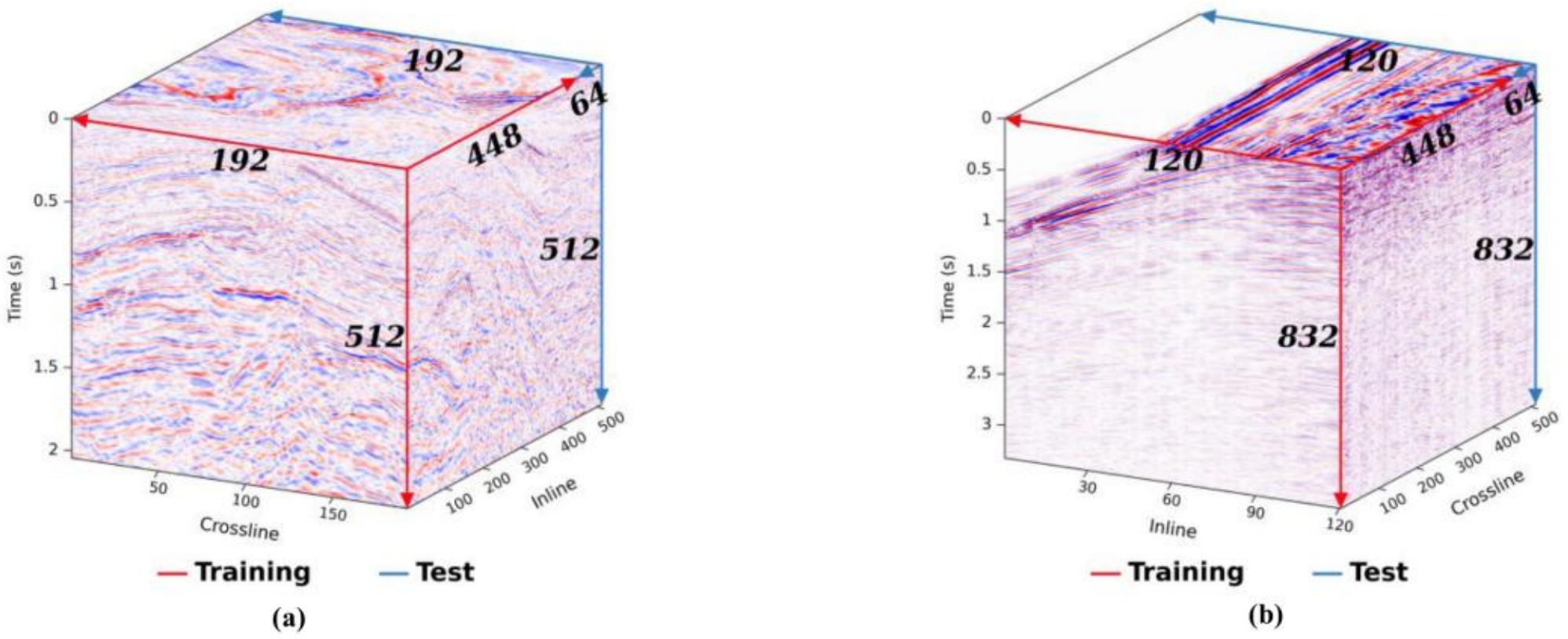

Fig. 6. Illustration of the training and testing data partitioning.

To evaluate the performance quantitatively, we use the peak signal-to-noise ratio (PSNR) and structural similarity index measure (SSIM). PSNR primarily measures the error between the reconstructed and ground-truth data and is calculated as follows:

$$\mathrm{PSNR} = 10\lg\left(\frac{\mathrm{MAX}^2}{\mathrm{MSE}}\right) \tag{21}$$

where MAX denotes the maximum amplitude of the reconstructed data, and MSE denotes the mean squared error, defined as follows:

$$\mathrm{MSE} = \frac{1}{N}\sum_{i=1}^{N}(x_i - y_i)^2 \tag{22}$$

where $x_i$ and $y_i$ denote the amplitude values of the $i$th voxel in the complete seismic volume $x$ and the reconstructed volume $y$, respectively, and $N$ is the total number of voxels in $x$. A higher PSNR value indicates a smaller difference between the reconstructed and complete seismic volumes.

SSIM evaluates reconstruction quality by comparing the structural information within local regions of the data. It is defined as follows:

$$\mathrm{SSIM} = \frac{(2\mu_x\mu_y + C_1)(2\sigma_{xy} + C_2)}{(\mu_x^2 + \mu_y^2 + C_1)(\sigma_x^2 + \sigma_y^2 + C_2)} \tag{23}$$

where $\mu_x$ and $\mu_y$ denote the local means of the complete and reconstructed data, respectively; $\sigma_x^2$ and $\sigma_y^2$ denote their local variances; $\sigma_{xy}$ represents their covariance; and $C_1$ and $C_2$ are two constants introduced to stabilize the calculation. An SSIM value closer to 1 indicates a higher structural similarity between the reconstructed data and the complete data (Wang et al., 2004). In our experiments, PSNR and SSIM are calculated using the corresponding functions implemented in the scikit-image library(van der Walt et al., 2014).

Across all experiments, the batch size is set to 2. During training, the interpolation time is sampled uniformly from $[0,1]$. The sampled continuous time is converted into an integer timestep label for the network’s time embedding using a scale parameter of $T = 2000$. The models are optimized using the Adam optimizer with an initial learning rate of $1.5 \times 10^{-4}$. All experiments are conducted on a server equipped with an NVIDIA GeForce RTX 4090 GPU (24 GB) and an AMD EPYC 7K62 48-core processor.

## 3.2 Results and Analysis

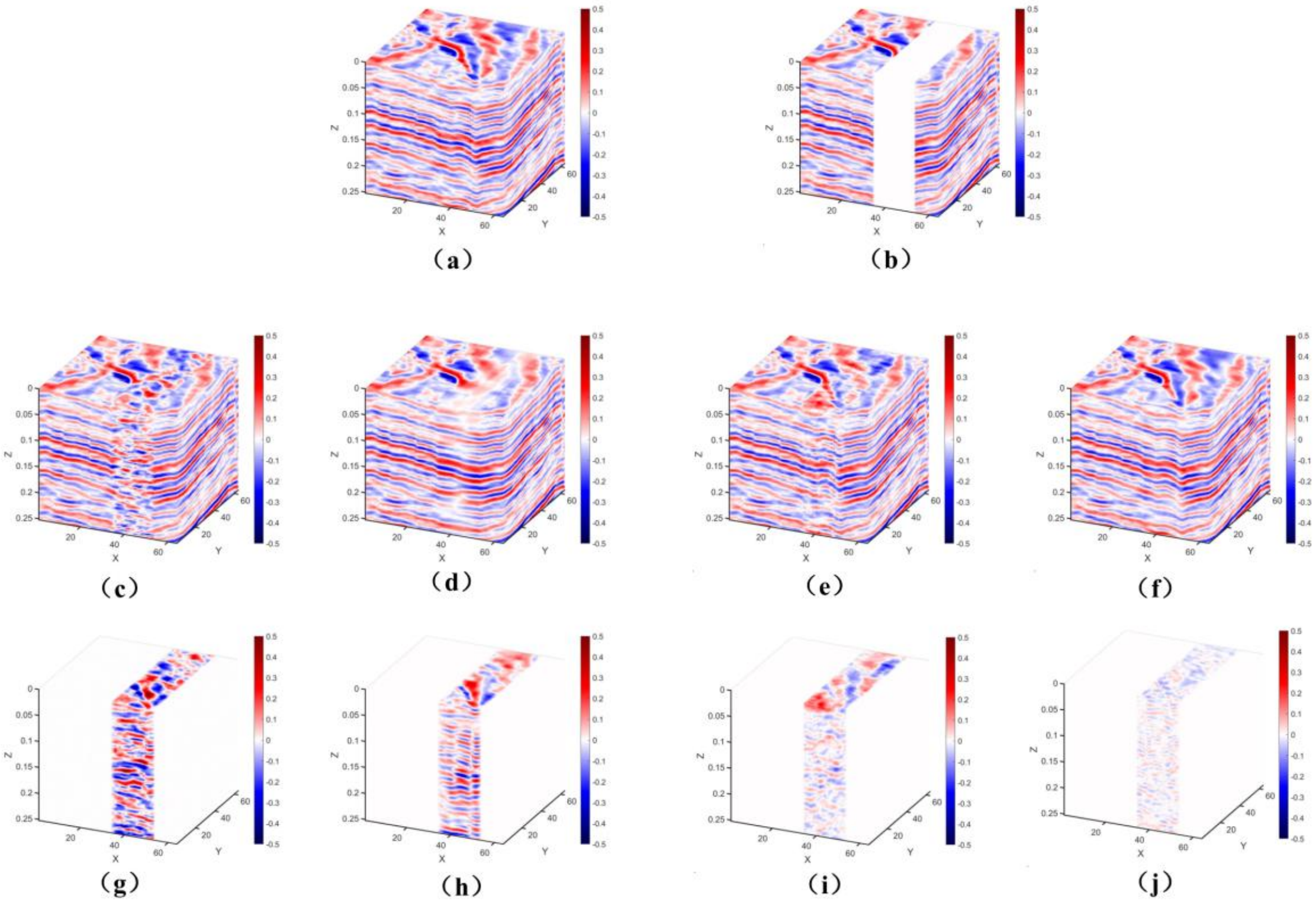

Fig. 7. Reconstruction results on the Kerry dataset. (a) Complete Kerry seismic data. (b) Seismic data with 30% continuous missing traces. (c)–(f) Reconstruction results obtained by POCS, MDA-GAN, SeisFusion, and OCFM, respectively. (g)–(j) Corresponding residuals of POCS, MDA-GAN, SeisFusion, and OCFM, respectively.

Figure 7 presents the reconstruction results on the Kerry dataset with 30% continuous missing traces. As shown in Fig. 7c, POCS struggles to recover the seismic traces within the missing region, resulting in noticeable discontinuities between the reconstructed traces and the observed data. In addition, significant signal leakage is evident in the residual image as shown in Fig. 7g. MDA-GAN partially recovers the missing seismic traces; however, the reconstructed traces exhibit noticeable amplitude attenuation (Fig. 7d), accompanied by significant signal leakage in the residual image (Fig. 7h). These results indicate the difficulty of reliably recovering seismic traces when large continuous gaps provide insufficient observational constraints. Compared with POCS and MDA-GAN, SeisFusion and the proposed OCFM achieve better reconstruction performance. In particular, OCFM better preserves the continuity of seismic reflection events and recovers fault structures more accurately than SeisFusion (Figs. 7e and f). This improvement can be attributed to the observation-conditioned velocity-field modeling and hybrid CNN–Transformer architecture, which jointly exploit local waveform characteristics and long-range spatial correlations to guide the reconstruction of missing traces. Furthermore, the residual maps (Figs. 7g–j) reveal less signal leakage for OCFM, indicating more accurate recovery of the missing seismic information. The quantitative results in Table 1 further confirm the superior reconstruction performance of OCFM, which achieves the highest PSNR and SSIM values on the Kerry dataset.

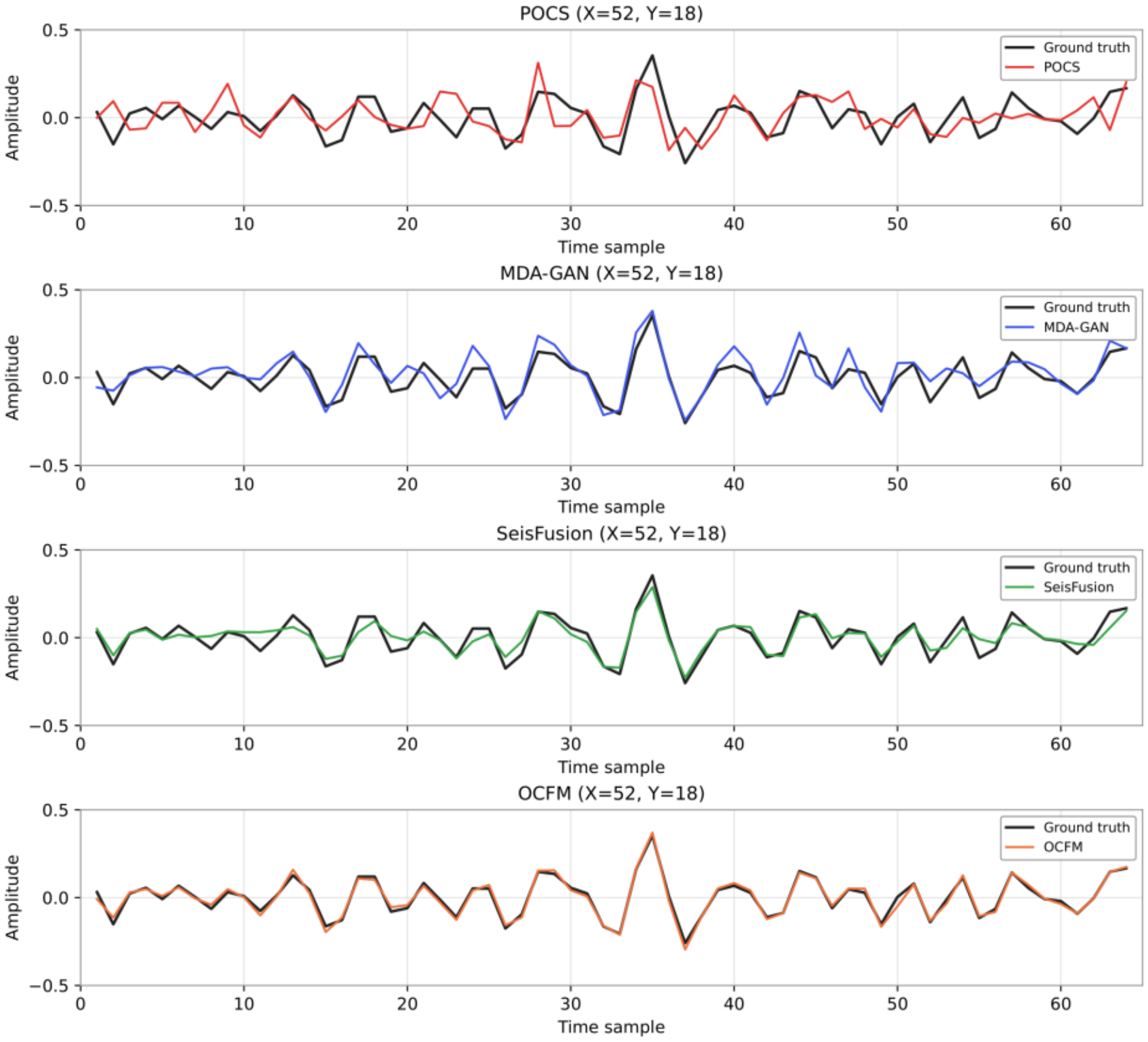

Fig. 8. Single-trace amplitude analysis on the Kerry dataset.

To further evaluate the reconstruction performance of the proposed OCFM method, we perform a single-trace amplitude comparison. Specifically, a seismic trace at spatial coordinates $(inline = 52, crossline = 18)$ is selected from the missing region, and the reconstructed waveforms obtained by different methods are compared with the corresponding ground-truth waveform. Figure 8 presents the single-trace amplitude comparisons. The reconstructed waveforms obtained by POCS exhibit noticeable amplitude differences compared with the ground-truth data. MDA-GAN generally captures the overall waveform characteristics, although some amplitude differences remain at individual peaks and troughs. SeisFusion provides a better match with the ground-truth waveform, although minor amplitude deviations remain. In contrast, the waveform reconstructed by OCFM closely matches the ground-truth waveform, with the two curves nearly overlapping throughout the trace. These results indicate that OCFM more accurately recovers the waveform characteristics and amplitude variations of the missing seismic trace.

Table 1. Quantitative comparison of different reconstruction methods on two seismic datasets.

| **Method** | **Kerry** | | **Mobil AVO Viking Graben Line 12** | |
| --- | --- | --- | --- | --- |
| | **PSNR/dB** | **SSIM** | **PSNR/dB** | **SSIM** |
| POCS | 25.8069 | 0.7082 | 21.5444 | 0.6386 |
| MDA-GAN | 34.2057 | 0.8991 | 36.7904 | 0.9431 |
| SeisFusion | 35.1479 | 0.9506 | 38.2409 | 0.9594 |
| OCFM | **39.4833** | **0.9835** | **40.2146** | **0.9895** |

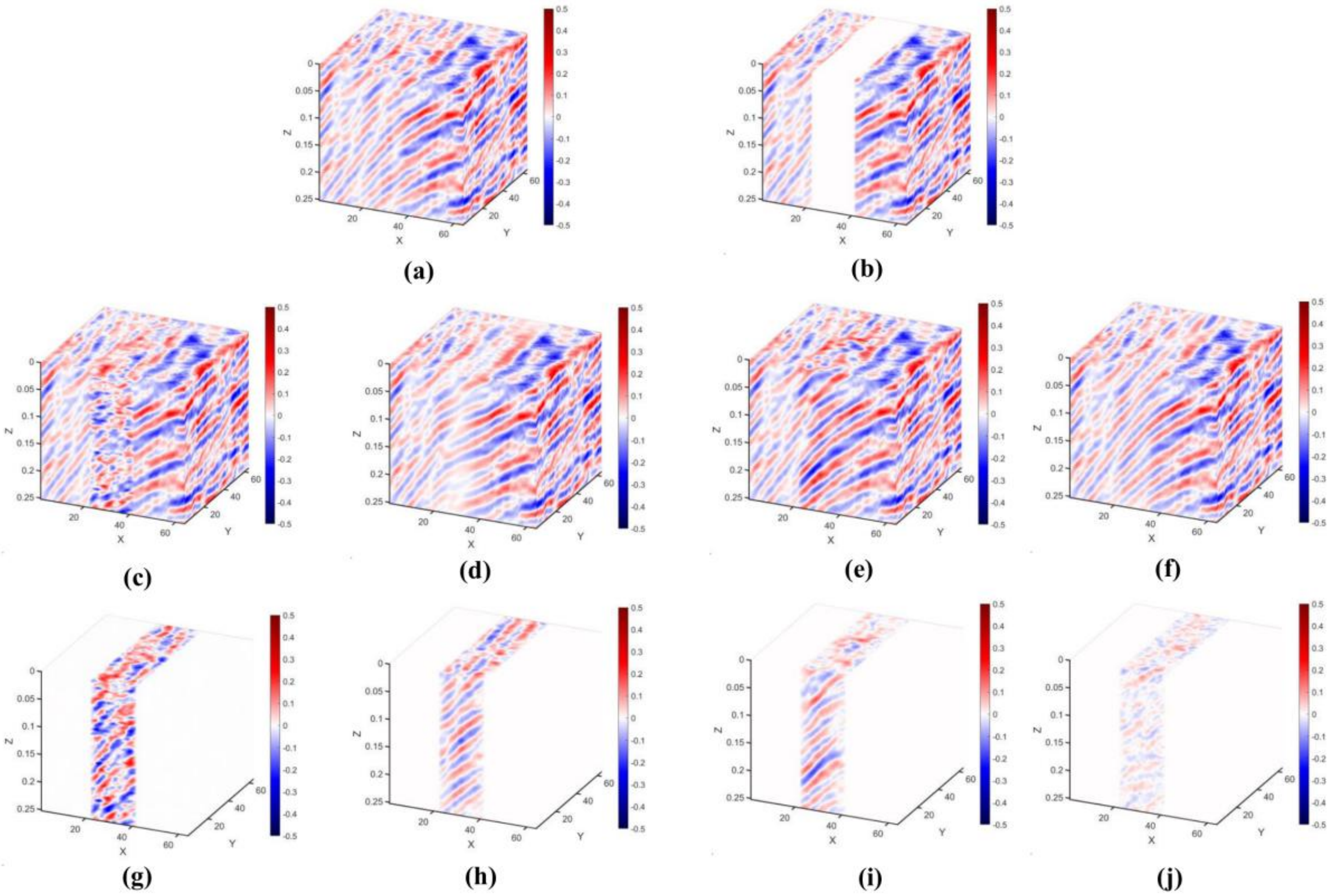

Fig. 9. Reconstruction results on the Mobil AVO Viking Graben Line 12 dataset. (a) Complete Mobil AVO Viking Graben Line 12 seismic data. (b) Seismic data with 30% continuous missing traces. (c)–(f) Reconstruction results obtained by POCS, MDA-GAN, SeisFusion, and OCFM, respectively. (g)–(j) Corresponding residuals of POCS, MDA-GAN, SeisFusion, and OCFM, respectively.

We also evaluate the reconstruction performance on the field prestack Mobil AVO Viking Graben Line 12 dataset. Figure 9 shows the reconstruction results for the AVO dataset with 30% continuous missing traces. As shown in Fig. 9c, POCS partially recovers the missing seismic traces, but noticeable differences remain between the reconstructed and original seismic data. MDA-GAN restores the main reflection events, although amplitude attenuation is somewhat evident within the missing region (Fig. 9d). SeisFusion provides improved reconstruction results (Fig. 9e). In comparison, OCFM more accurately recovers the seismic reflection events and maintains better consistency with the measured traces (Fig. 9f). The corresponding residual maps (Figs. 9g–j) show less residual seismic energy for OCFM, indicating reduced signal leakage compared with the other methods. These observations are further supported by the quantitative results in Table 1, where OCFM achieves the highest PSNR (40.2146 dB) and SSIM (0.9895) among the evaluated methods.

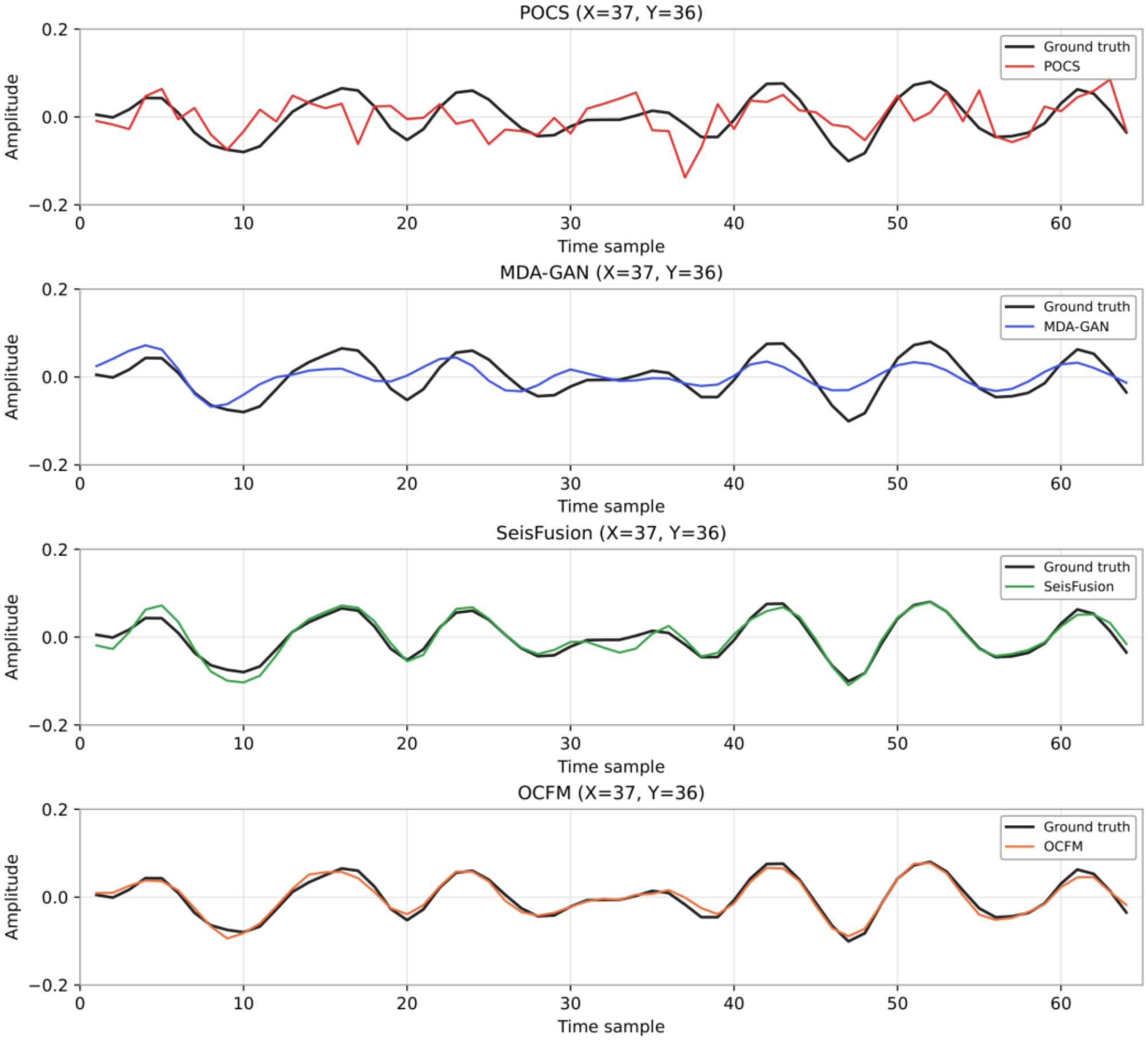

Fig. 10. Single-trace amplitude analysis on the Mobil AVO Viking Graben Line 12 dataset.

To evaluate the accuracy of waveform amplitude recovery, Fig. 10 compares a seismic trace at spatial coordinates $(inline = 37, crossline = 36)$ reconstructed by different methods on the Mobil AVO Viking Graben Line 12 dataset. The POCS result shows noticeable differences from the ground-truth trace. MDA-GAN generally recovers the waveform characteristics, although some amplitude attenuation remains at individual peaks and troughs. SeisFusion provides a closer match to the reference trace, with relatively small amplitude differences. In comparison, the waveform reconstructed by OCFM closely follows the ground truth over most of the samples, indicating more accurate recovery of waveform characteristics and amplitude variations.

# 4 Discussion

In this section, we further investigate the proposed OCFM method from three perspectives. First, reconstruction performance under random and regular missing patterns is evaluated to examine its applicability to different missing-data scenarios. Second, uncertainty quantification is performed to assess the variability of reconstructed seismic data through repeated sampling. Finally, the computational cost of OCFM is analyzed to evaluate its inference efficiency compared with existing reconstruction methods.

## 4.1 Reconstruction Under Random and Regular Missing Patterns

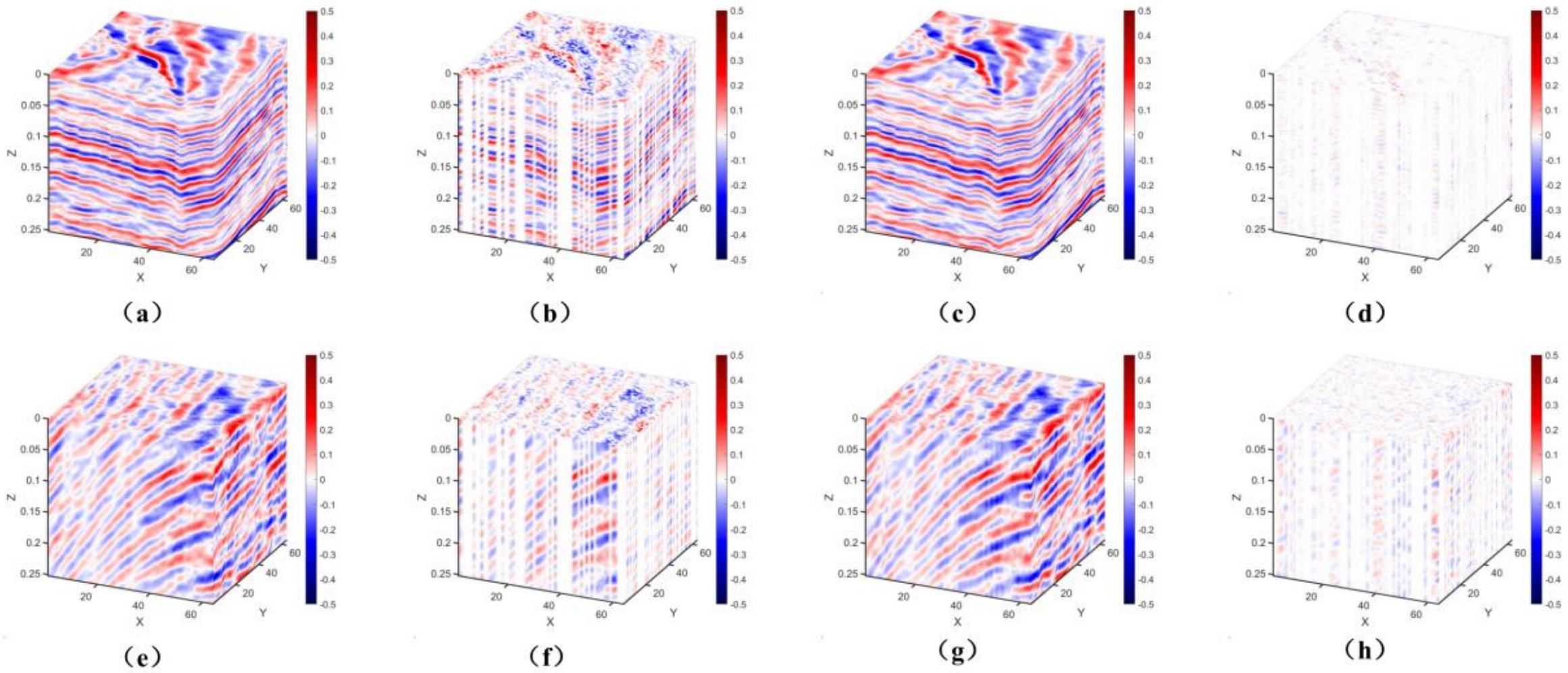

Fig. 11. Reconstruction results under 50% random missing-trace conditions on the Kerry dataset (top row) and the Mobil AVO Viking Graben Line 12 dataset (bottom row). (a), (e) Complete seismic data; (b), (f) incomplete observations; (c), (g) reconstruction results obtained by OCFM; and (d), (h) corresponding residuals.

The preceding experiments demonstrate the effectiveness of OCFM in reconstructing 3D seismic data with large continuous gaps. To further evaluate its applicability to different missing patterns, we investigate reconstruction performance under random and regular missing conditions. Unlike continuous missing, random missing generally retains neighboring observed traces, providing stronger local constraints for reconstruction. Regular missing, however, increases the effective trace spacing and reduces the available spatial sampling information.

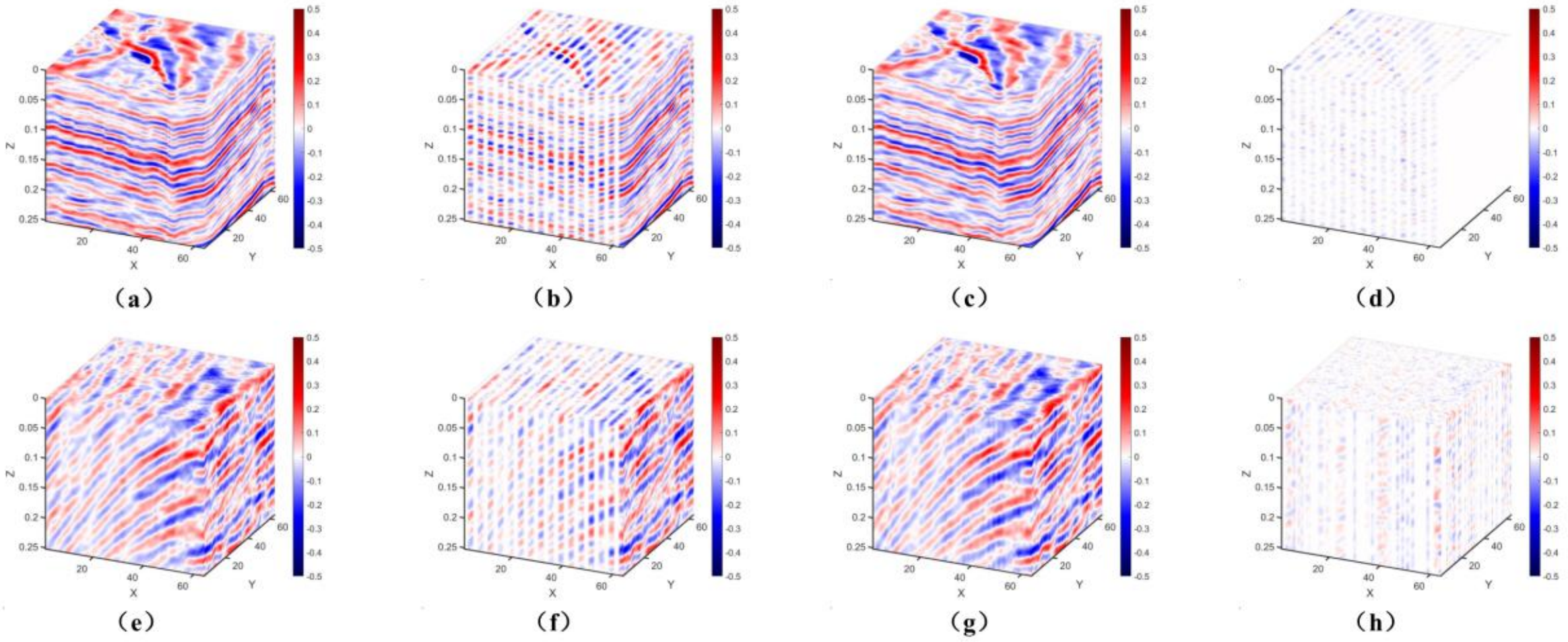

Fig. 12. Reconstruction results under 50% regular missing-trace conditions on the Kerry dataset (top row) and the Mobil AVO Viking Graben Line 12 dataset (bottom row). (a), (e) Complete seismic data; (b), (f) incomplete observations; (c), (g) reconstruction results obtained by OCFM; and (d), (h) corresponding residuals.

Figures 11 and 12 present the reconstruction results under 50% random and regular missing-trace conditions, with the corresponding quantitative results reported in Table 2. As shown in the figures, OCFM effectively recovers the missing seismic traces under both missing patterns, maintaining good continuity between the reconstructed and observed traces. However, slight signal leakage remains visible in the corresponding residual images. The quantitative results in Table 2 further confirm that OCFM achieves relatively good reconstruction performance under both random and regular missing conditions, demonstrating its applicability to different missing patterns.

Table 2. Quantitative evaluation under 50% random and 50% regular missing-trace conditions.

| | **Kerry** | | **Mobil AVO Viking Graben Line 12** | |
| --- | --- | --- | --- | --- |
| | **PSNR/dB** | **SSIM** | **PSNR/dB** | **SSIM** |
| 50% Random | 41.1817 | 0.9905 | 41.5164 | 0.9873 |
| 50% Regular | 40.9903 | 0.9705 | 40.1183 | 0.9793 |

## 4.2 Uncertainty Quantification

To evaluate the reconstruction reliability of the proposed method, we further conduct an uncertainty quantification experiment. Keeping the incomplete seismic data and sampling mask fixed, we generate 50 independent reconstructions with the trained OCFM model by varying only the initial Gaussian noise. The observations and model parameters are held constant. We compute the ensemble mean, voxel-wise standard deviation, and empirical prediction intervals. We use these statistics to compare the realizations and estimate uncertainty in the reconstructed amplitudes.

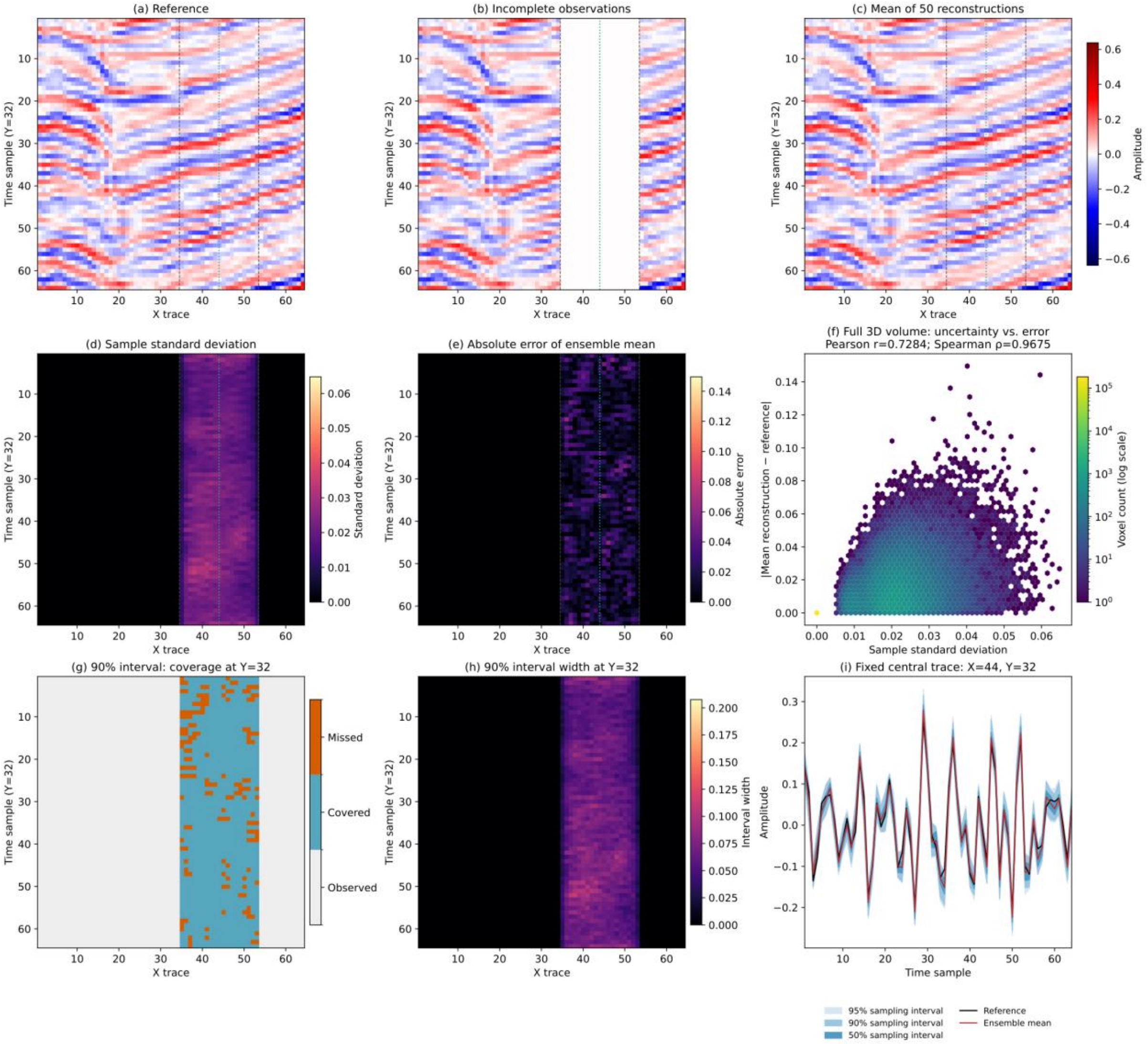

Fig. 13. Uncertainty quantification results of the proposed OCFM method under continuous missing-trace conditions. (a) Complete reference seismic data; (b) incomplete observations; (c) mean of 50 reconstruction realizations; (d) voxel-wise standard deviation; (e) absolute error of the ensemble mean; (f) correlation between predictive uncertainty and reconstruction error; (g) coverage of the 90% empirical prediction interval; (h) width of the 90% prediction interval; (i) seismic trace comparison with 50%, 90%, and 95% empirical prediction intervals.

Figure 13(a) shows the complete seismic data, and panel (b) shows the incomplete observations with continuous missing traces. Figure 13(c) presents the mean of the 50 reconstruction realizations. As shown, the ensemble mean effectively recovers the seismic structures within the missing region, indicating that the proposed method can exploit the structural information from the observed traces to reconstruct the missing seismic data.

Figure 13(d) and Figure 13(e) show the voxel-wise standard deviation of the 50 reconstruction realizations and the absolute error between the ensemble mean and the ground-truth data, respectively. Owing to the observation-consistency constraint, both the standard deviation and reconstruction error are nearly zero in the observed region, demonstrating that the proposed method preserves the acquired seismic information. The continuous gap contains no direct observations, yet the standard deviation remains relatively low, and reconstruction errors occur only in a few localized areas. The recovered seismic structures match those in the ground truth. Reconstructions generated independently also differ only slightly, so OCFM appears stable when the input observations are fixed.

In Figure 13(f), we plot the sample-wise standard deviation against the absolute reconstruction error over the full 3D seismic volume. The Pearson correlation is 0.7284, and the Spearman rank correlation is 0.9675. Both are positive, indicating that reconstruction realizations vary more at locations where the reconstruction error is larger.

We further assess the reliability of the reconstructed seismic data by examining whether the ground-truth amplitudes fall within the empirical prediction intervals. Figure 13(g) shows the coverage of the 90% prediction intervals for the ground-truth seismic amplitudes at different sampling locations. As shown, most seismic samples within the continuous missing region fall within their corresponding prediction intervals. Figure 13(h) presents the spatial distribution of the prediction interval width. The interval widths are mainly concentrated in the missing region and vary across spatial locations, reflecting differences in the dispersion of the reconstructed amplitudes.

Figure 13(i) further compares the reference seismic trace and the ensemble-mean reconstruction at the center of the missing region, together with the 50%, 90%, and 95% empirical prediction intervals. The ensemble-mean waveform closely follows the corresponding ground-truth seismic trace. Higher nominal prediction interval levels produce wider intervals, reflecting a greater range of reconstructed seismic amplitudes. The agreement between the reconstructed and ground-truth waveforms indicates that OCFM preserves the main waveform characteristics in the missing region, while the prediction intervals derived from repeated sampling provide information about the variability of the reconstructed amplitudes.

Overall, the proposed OCFM method effectively reconstructs the missing seismic data while preserving consistency with the available observations. Moreover, the relatively low variability across reconstruction realizations and the empirical prediction intervals provide useful information for assessing reconstruction stability and uncertainty under continuous missing-trace conditions.

## 4.3 Computational Cost Analysis

We also compare the computational cost. Specifically, we measure how long the three deep learning methods take to reconstruct the Kerry 3D dataset. All methods are evaluated under identical hardware conditions on an NVIDIA GeForce RTX 4090 GPU with 24 GB of memory. Their training and test times are reported in Table 3. MDA-GAN requires the longest training time because its generator and discriminator are optimized through iterative adversarial training. SeisFusion performs iterative reverse sampling with reconstruction guidance during inference, which contributes to its relatively high computational cost. In contrast, OCFM employs deterministic velocity-field sampling with a small number of integration steps during testing, requiring only 21.6 s for inference while maintaining high reconstruction performance at a relatively low computational cost.

Table 3. Training and testing time of different methods.

| | MDA-GAN | SeisFusion | OCFM |
| --- | --- | --- | --- |
| Train time | 28.16 h | 22.78 h | 13.33 h |
| Test time | 3.5 s | 828 s | 21.6 s |

# 5 Conclusion

We proposed an observation-conditioned flow-matching (OCFM) method for 3D seismic data reconstruction, particularly under large continuous missing conditions. By learning an observation-conditioned velocity field, the proposed method models the conditional distribution of complete seismic data given incomplete observations, enabling probabilistic reconstruction while preserving the observed seismic traces. A hybrid CNN–Transformer network was developed to capture both local waveform features and long-range spatial correlations, improving the recovery of seismic structures in poorly observed regions. A cosine-annealed missing-ratio curriculum is employed during training to gradually expose the network to more challenging reconstruction conditions, particularly those involving large continuous gaps. OCFM reconstructs the missing seismic data by integrating the learned velocity field through an ODE solver, requiring fewer sampling steps than the diffusion-based method used for comparison. Experiments involving one poststack seismic dataset and one prestack dataset show that OCFM achieves higher PSNR and SSIM values than the evaluated GAN-based and diffusion-based methods under large continuous missing-trace conditions. In addition, repeated reconstructions with different initial noise realizations allow the variability of reconstructed seismic amplitudes to be examined, providing a basis for assessing reconstruction uncertainty and stability.

# Data and Materials Availability

The seismic datasets used in this study are publicly available at https://wiki.seg.org/wiki/Open_data.